\documentclass[aps,pra,reprint,showpacs,longbibliography]{revtex4-2}  

\usepackage{graphicx}
\usepackage{multirow}
\usepackage{amsmath,amsfonts,amssymb}
\usepackage{bm}
\usepackage{dcolumn}
\usepackage{nicefrac}

\begin{document}

\title{Calculation of energy levels, hyperfine-structure constants, and $E1$ transition amplitudes in $^{231}$Pa$^+$}

\author{S.~G.~Porsev$^{1}$}
\author{C.~Cheung$^{1}$}
\author{M.~S.~Safronova$^{1}$}

\affiliation{
$^1$Department of Physics and Astronomy, University of Delaware, Newark, Delaware 19716, USA}

\date{\today}

\begin{abstract}
We investigate the electronic structure of singly ionized protactinium, Pa$^+$, using the configuration-interaction method combined with an all-order treatment of core-valence correlations. We calculate excitation energies for both even- and odd-parity states and evaluate corrections due to effective three-electron interactions, which shift many of the levels by several hundred $\mathrm{cm}^{-1}$. The calculated excitation energies exhibit good convergence with respect to the CI space and show reasonable agreement with the available experimental data. We also calculate $g$-factors, hyperfine-structure constants, and electric-dipole transition amplitudes, providing theoretical predictions for states whose properties have not yet been measured.
\end{abstract}

\maketitle

\section{Introduction}
An accurate theoretical description of atoms and ions with several valence electrons remains a challenging problem in atomic-structure theory.
The challenge is particularly pronounced in heavy open-shell systems, where relativistic effects, strong electron correlations, and extensive
configuration mixing can produce dense spectra. Such systems provide stringent tests of relativistic many-body methods and their ability to reproduce experimental energy levels and predict properties of states that have not yet been characterized experimentally.

Protactinium is of particular interest for searches for new sources of CP violation with atomic and molecular
electric dipole moments (EDMs)~\cite{SafBudDem18,ChuFieRam19}. In odd-mass nuclei of the light-actinide region,
octupole (pear-shaped) deformation can give rise to parity doublets, pairs of close-lying levels with the same angular
momentum and opposite parity. The $P,T$-odd nuclear interaction mixes the doublet levels. The dominant
contribution to the collective Schiff moment, which induces an EDM of the atom or molecule~\cite{SusFlaKhr84}, scales
inversely with the splitting of such doublet~\cite{AueFlaSpe96,SpeAueFla97} making such systems of particular interest to EDM searches. The $5/2^{+}$ ground state of $^{229}$Pa was
predicted to have a nearly degenerate $5/2^{-}$ doublet~\cite{Cha80}, which was reported at
$220(50)$~eV~\cite{AhmGinBet82}; a reanalysis gives $60(50)$~eV but does not establish the existence of the
doublet~\cite{AhmChaGre15}. If the splitting is this small, $^{229}$Pa is predicted to have the largest Schiff moment
among the nuclei considered so far. A measurement of the splitting with sub-eV precision at the Facility for Rare
Isotope Beams has recently been proposed~\cite{UdrBoyChe26}. The EDM searches are envisioned with $^{229}$Pa ions in
optical crystals~\cite{Sin19} and with the molecular ion $^{229}$PaF$^{3+}$~\cite{ArrAthAu24}. 

These proposals motivate accurate electronic-structure studies of protactinium and its ions. The data are particularly sparse for Pa ion even at low
energies, especially for odd-parity levels. The experimental $g$ factors are available for only a few levels.
Although hyperfine splittings have been observed in Pa$^+$~\cite{Gia67}, we are not aware of published experimental
determinations of its magnetic-dipole and electric-quadrupole hyperfine constants $A$ and $B$ or of absolute transition
probabilities. The transition energies and $E1$ amplitudes calculated here are needed to identify Pa$^+$ levels and
to assess candidate transitions for state preparation, cooling, and detection of trapped Pa$^+$. Hyperfine constants
combined with calculated electronic factors give access to nuclear moments, as demonstrated for
$^{229}$Th$^{3+}$~\cite{SafSafRad13}. The nuclear magnetic dipole and electric quadrupole moments of $^{229}$Pa, to our knowledge, have not
been measured. Comparison with the Pa$^+$ spectrum also tests
relativistic many-body methods in the actinides and provides a benchmark for calculations of other Pa ions.

From the standpoint of atomic theory, protactinium is a particularly interesting example of a complex atomic system. With nuclear charge $Z=91$ and an open $5f$ shell, its spectrum
exhibits strong configuration mixing and a high density of electronic states. The complexity of neutral Pa was investigated by Viatkina, Kozlov, and Flambaum~\cite{ViaKozFla17}, who used configuration-interaction calculations to study statistical properties of its energy-level spectrum. They found that levels within individual $J^\pi$ manifolds exhibit characteristics of many-body quantum chaos and that the spectrum is sensitive to small perturbations. Their analysis also demonstrated that effective three-electron interactions (TEI) can make significant contributions to the electronic structure of Pa.
These findings underscore the challenges of describing this system quantitatively using conventional atomic-structure methods.

An important question is whether a relativistic many-body approach that treats electron correlations to high orders can provide an accurate description
of such a complex system. In the present work, we address this question for singly ionized protactinium. Pa$^+$ has four valence electrons and can
therefore be treated using the configuration-interaction method combined with an all-order treatment of core-valence correlations (CI+all-order). This approach incorporates important classes of core-valence correlation effects to all orders while treating interactions among the valence electrons
explicitly within the CI method.

The experimental information available for Pa$^+$ is relatively limited. 
While the energy levels of the low-lying states have been established experimentally, other properties, such as hyperfine-structure constants and transition amplitudes, remain largely unexplored. Pa$^+$ thus provides an opportunity to test the predictive capabilities of the CI+all-order method for a complex actinide ion with four valence electrons.
Comparison with the available experimental spectrum provides a test of the method and establishes a basis for predicting properties of states that have not yet been characterized experimentally.

In this work, we perform CI+all-order calculations of the energy levels, $g$-factors, hyperfine-structure (hfs) constants, and electric-dipole ($E1$) transition amplitudes of Pa$^+$. We compare the calculated excitation energies with the available experimental data for both even- and odd-parity states
and examine convergence with respect to the CI space. We also evaluate TEI corrections and assess their contributions to the excitation energies and hfs constants. The calculated $g$-factors, hfs constants, and $E1$ transition amplitudes provide additional information about the atomic states and predictions for future experiments.
\section{Atomic Structure Calculations}
We employ the configuration-interaction method combined with either (i) many-body perturbation theory (MBPT), which treats core-valence correlations
to second order in the residual Coulomb interaction (CI+MBPT), or (ii) the linearized coupled-cluster single-double (LCCSD) method, which treats these correlations to all orders (CI+all-order).

The CI wave function is represented as a linear combination of many-electron basis states with a given total angular momentum $J$ and parity,
\begin{equation}
\Psi_J = \sum_i c_i\Phi_i.
\end{equation}
The coefficients $c_i$ and the corresponding energies are obtained by diagonalizing the effective Hamiltonian
\begin{equation}
H^\mathrm{eff}=H_1+H_2,
\end{equation}
where $H_1$ and $H_2$ are the one- and two-electron parts of the effective Hamiltonian, respectively.

In both the CI+MBPT and CI+all-order methods, core excitations are accounted for through correlation corrections to the effective Hamiltonian.
The one-electron part is modified according to
\begin{equation}
H_1\rightarrow H_1+\Sigma_1,
\end{equation}
where $\Sigma_1$ accounts for one-electron core-valence correlations. The two-electron part is modified similarly,
\begin{equation}
H_2\rightarrow H_2+\Sigma_2,
\end{equation}
where $\Sigma_2$ accounts for the corresponding two-electron correlation corrections. The operators $\Sigma_1$ and $\Sigma_2$ are calculated using
either MBPT or LCCSD, thereby including the relevant core-valence correlation effects to second or all orders, respectively.

Detailed descriptions of the CI+MBPT and CI+all-order methods and the corresponding equations are given in Refs.~\cite{DzuFlaKoz96}
and~\cite{SafKozJoh09}, respectively. All calculations were performed using the parallel CI package described in Ref.~\cite{CheKozPor25}.

We treat Pa$^+$ as a four-valence-electron system with the closed-shell core $[1s^2 \ldots 6p^6]$. The initial self-consistent Dirac-Hartree-Fock
calculation, including the Breit interaction, was performed for the core electrons. The $5f$, $6d$, $7s$, and $7p$ orbitals were then constructed in the frozen-core potential. Virtual orbitals were generated using the recurrent procedure described in Refs.~\cite{KozPorFla96,KozPorSaf15}. The basis set
included partial waves with orbital angular momentum up to $l=6$ and principal quantum numbers up to $n=35$.

The coupled-cluster equations were solved in a basis of single-particle states. The sums over excited states in the equations for the single- and
double-excitation coefficients included all basis orbitals. Quantum-electrodynamic (QED) corrections were included following Refs.~\cite{ShaTupYer13,TupKozSaf16}.

For the four-valence-electron CI calculations, we included all single and double excitations from ten even-parity configurations, including $5f^2 7s^2$, $5f^2 6d7s$, and $5f^2 6d^2$, to orbitals up to $22spdf\!g$. The odd-parity CI space was constructed from nine configurations, including $5f6d^2 7s$, $5f^3 7s$, and $5f6d7s7d$. Here, $22spdf\!g$ denotes that excitations to all orbitals with principal quantum number up to $n=22$ are included for the $s$, $p$, $d$, $f$, and $g$ partial waves. We assessed convergence with respect to the CI space by comparing calculations using the $20spdf\!g$ and $22spdf\!g$ CI spaces. The resulting energy differences do not exceed $40~\mathrm{cm}^{-1}$ for the states considered. This convergence supports the use of the $22spdf\!g$ space in the subsequent calculations of hyperfine-structure constants and $E1$ transition amplitudes.

Table~\ref{Energies} presents the excitation energies calculated using the CI+MBPT and CI+all-order approximations with the $22spdf\!g$ CI space.
Even for the lowest-lying even-parity states, the two approximations differ substantially, with differences in the calculated excitation energies reaching approximately 700--800~cm$^{-1}$.

Most of the odd-parity states are not reproduced at the CI+MBPT level, reflecting the strong sensitivity of their energies
and wave functions to higher-order core-valence correlations and the resulting changes in configuration mixing at the CI+all-order stage. For example, for
the lowest-lying odd-parity state, the dominant configuration at the CI+MBPT level is $5f^3 7s$, with a weight of 60\%, whereas the
$5f 6d^2 7s$ configuration has a weight of 15\%. At the CI+all-order level, the $5f 6d^2 7s$ configuration becomes dominant, with a weight of about 50\%,
while the weight of $5f^3 7s$ decreases to 8\%. Such a substantial redistribution of configuration weights indicates a pronounced change in the wave
function and, consequently, in the calculated properties of the state. Similar changes occur for most of the other odd-parity states, explaining why
their spectra are particularly difficult to reproduce at the CI+MBPT level. These results demonstrate the importance of higher-order core-valence
correlations for an accurate description of the Pa$^+$ spectrum.
\begin{table*}[tbp]
\caption{\label{Energies}
Excitation energies (in cm$^{-1}$), calculated using the CI+MBPT and CI+all-order methods with the $22spdf\!g$ CI space, are given in columns labeled ``CI+MBPT'' and ``CI+All''. The QED and TEI corrections
are listed in cm$^{-1}$ in the respective columns. The final theoretical energies are obtained by adding these corrections to the CI+all-order results. The main configurations and the theoretical and experimental $LS$-coupling designations are also listed. The differences between the final theoretical and experimental energies are given in the last column.}
\begin{ruledtabular}
\begin{tabular}{rrccccccccr}
\multicolumn{3}{c}{}& \multicolumn{5}{c}{Theory}  & \multicolumn{2}{c}{Experiment~\cite{BlaWya92}} & \multicolumn{1}{c}{Diff.}\\
& \multicolumn{1}{c}{Config.} & \multicolumn{1}{l}{Level}  & \multicolumn{1}{c}{CI+MBPT}
& \multicolumn{1}{c}{CI+All} & \multicolumn{1}{c}{QED}
& \multicolumn{1}{c}{TEI}     & \multicolumn{1}{c}{Final} & \multicolumn{1}{c}{Level}  & \multicolumn{1}{c}{Energy} & \\
\hline \\ [-0.6pc]
Even & $5f^2 7s^2$  & $^3\!H_4$      &    0   &    0  &    0 &   0  &    0  & $^3\!H_4$    &   0   &   0  \\
     & $5f^2 6d 7s$ & $ J = 5 $      &  2032  &  1319 & -179 & -292 &   848 & $^5\!K_5$    &  823  &   25 \\
     & $5f^2 6d 7s$ & $ J = 4 $      &  2432  &  2260 & -166 & -416 &  1678 & $^5\!I_4$    & 1745  &  -67 \\
     & $5f^2 6d 7s$ & $ J = 6 $      &  3006  &  2196 & -196 & -236 &  1765 & $^5\!K_6$    & 1764  &    1 \\
     & $5f^2 6d 7s$ & $ J = 5 $      &  3247  &  2858 & -167 & -340 &  2351 & $^5\!I_5$    & 2556  & -205 \\
     & $5f^2 7s^2$  & $^3\!F_2$      &  3507  &  2968 &   -4 &  -47 &  2916 & $^3\!F_2$    & 3151  & -235 \\
     & $5f^2 6d 7s$ & $ J = 3 $      &  5063  &  4110 & -161 & -126 &  3824 & $(^5\!H?)_3$ & 4011  & -187 \\
     & $5f^2 7s^2$  & $^3\!H_5$      &  4858  &  4535 &    9 &  -36 &  4508 & $^3\!H_5$    & 4448  &   60 \\
     & $5f^2 6d 7s$ & $ J = 5 $      &  5691  &  4948 & -160 & -259 &  4529 & $(^3\!I?)_5$ & 4716  & -187 \\
     & $5f^2 6d 7s$ & $ J = 4 $      &  5927  &  4978 & -162 & -130 &  4686 & $J=4$        & 4895  & -209 \\
     & $5f^2 6d 7s$ & $ J = 6 $      &  6571  &  5528 & -209 & -390 &  4929 & $^3\!K_6$    & 4925  &    4 \\
     & $5f^2 6d 7s$ & $ J = 7 $      &  7016  &  6002 & -168 & -312 &  5522 & $^5\!K_7$    & 5459  &   63 \\[0.4pc]
Odd  & $5f 6d^2 7s$ & $ J = 4 $      &        &  5374 &  -62 & -475 &  4836 & $^5\!I_4^o$  & 4752  &   84 \\
     & $5f 6d^2 7s$ & $ J = 3 $      & 10199  &  5703 &  -68 & -513 &  5122 & $J=3$        & 5088  &   34 \\
     & $5f 6d^2 7s$ & $ J = 4 $      &        &  6845 &  -74 & -505 &  6266 & $J=4$        & 6239  &   27 \\
     & $5f 6d^2 7s$ & $ J = 5 $      &        &  7200 & -103 & -464 &  6633 & $J=5$        & 6515  &  118 \\
     & $5f 6d 7s^2$ & $ J = 2 $      &        &  7535 &   32 & -403 &  7164 &              &       &      \\
     & $5f 6d^2 7s$ & $ J = 4 $      &        &  8048 &  -14 & -492 &  7543 & $J=4$        & 7313  &  230 \\
     & $5f 6d^2 7s$ & $ J = 2 $      &        &  9733 &  -83 & -284 &  9366 &              &       &      \\
     & $5f 6d^2 7s$ & $ J = 3 $      &        & 10341 &  -26 & -486 &  9829 &              &       &      \\
     & $5f 6d^2 7s$ & $^5\!I_6$      &        & 10710 &  -93 & -504 & 10113 &              &       &
\end{tabular}
\end{ruledtabular}
\end{table*}

The CI calculation yields states with definite total angular momentum $J$ and parity, as well as approximate values of the total orbital angular
momentum $L$ and total spin $S$. We assign $LS$-coupling designations to states for which both $L$ and $S$ are closer to integers than to half-integers. For example, for the ground state, we obtain $J=4$, $L \approx 4.92$, and $S \approx 0.96$, corresponding to the $^3\!H_4$ designation. The same criterion is applied to the other even-parity states dominated by the $5f^2 7s^2$ configuration.

For nearly all other states considered, at least one of the calculated $L$ and $S$ values is closer to a half-integer than to an integer. We therefore do not assign $LS$-coupling designations to these states. Instead, we label them by their final theoretical excitation energies in cm$^{-1}$, with the corresponding total angular momentum $J$ as a subscript. For example, for the $5f^2 6d7s~ J=5$ state at $4529~\mathrm{cm}^{-1}$, we obtain $L \approx 5.47$
and $S \approx 1.54$; this state is therefore designated as $4529_5$.
The $LS$-coupling designations inferred from the calculated wave functions and listed in the third column agree well with the corresponding experimental assignments given in the ninth column.

The QED corrections are listed in the column labeled ``QED'' in Table~\ref{Energies}. Their magnitudes range from a few to several hundred cm$^{-1}$, depending on the state. These corrections are relatively small for the $5f^2 7s^2$ states, which share the main configuration of the ground state.
They are generally larger for odd-parity levels and for even-parity states dominated by the $5f^2 6d 7s$ configuration.

The analysis of Ref.~\cite{ViaKozFla17} demonstrated that TEI can make substantial contributions to the spectrum of Pa. We therefore calculated the TEI corrections following the procedure described in Ref.~\cite{KozSafPor16}. The results are listed in the ``TEI'' column of Table~\ref{Energies}. For most of
the states considered, the TEI corrections shift the excitation energies by several hundred $\mathrm{cm}^{-1}$. These corrections are particularly significant for low-lying states, whose excitation energies are relatively small. The corrections are considerably smaller, approximately
40--50~cm$^{-1}$, for the $^3\!F_2$ and $^3\!H_5$ states dominated by the $5f^2 7s^2$ configuration.

The final theoretical excitation energies in Table~\ref{Energies} are obtained by adding the QED and TEI corrections to the CI+all-order results.
The resulting energies show reasonable agreement with the available experimental values for both even- and odd-parity states. This comparison also
demonstrates the importance of including TEI corrections for an accurate description of the Pa$^+$ spectrum.

In the CI+all-order approach, core-valence correlation corrections are treated within the LCCSD approximation. Consequently, contributions from triple excitations involving core electrons and nonlinear coupled-cluster terms are omitted. In addition, no corrections for basis-set incompleteness are applied to the calculated excitation energies. The theoretical excitation energies show reasonable agreement with the available experimental values at this level of approximation. This suggests that the net effect of the omitted contributions may be relatively small, possibly owing to partial cancellation among them.
\subsection{$g$-factors and hyperfine-structure constants}
We calculated the electronic $g$-factors and the magnetic-dipole and electric-quadrupole hfs constants $A$ and $B$ for the low-lying states. In addition
to the QED and TEI corrections, we included random-phase-approximation (RPA) corrections and corrections beyond RPA, namely, the core Brueckner, structural radiation, and two-particle corrections~\cite{DzuKozPor98,DzuFlaSil87}. We also included the wave-function normalization corrections described in Ref.~\cite{DzuFlaKoz96}.

The calculated $g$-factors are relatively insensitive to the correlation corrections considered here. We therefore report the final values obtained at the CI+all-order stage, including the relevant corrections. Unless stated otherwise, the calculations use the $22spdf\!g$ CI space. Table~\ref{g} compares
our results with the few available experimental values. The agreement is good.
\begin{table}[tbp]
\caption{Theoretical $g$-factors ($g$) obtained at the CI+all-order stage, including the relevant corrections, compared with the available
experimental values ($g_{\rm exp}$)~\cite{BlaWya92}.}
\label{g}%
\begin{ruledtabular}
\begin{tabular}{lcccc}
     &  Config.     &   Level    & $g_{\rm exp}$ &     $g$     \\
\hline \\ [-0.5pc]
Even & $5f^2 7s^2$  & $^3\!H_4$  &     0.820    &    0.816     \\
     & $5f^2 6d 7s$ & $ 848_5 $  &              &    0.715     \\
     & $5f^2 6d 7s$ & $ 1678_4$  &              &    0.673     \\
     & $5f^2 6d 7s$ & $ 1765_6$  &              &    0.933     \\
     & $5f^2 6d 7s$ & $ 2351_5$  &              &    0.970     \\
     & $5f^2 7s^2$  & $^3\!F_2$  &     0.680    &    0.689     \\
     & $5f^2 6d 7s$ & $ 3824_3$  &              &    0.587     \\
     & $5f^2 7s^2$  & $^3\!H_5$  &     1.02     &    1.031     \\
     & $5f^2 6d 7s$ & $ 4529_5$  &              &    0.976     \\
     & $5f^2 6d 7s$ & $ 4686_4$  &              &    0.985     \\
     & $5f^2 6d 7s$ & $ 4929_6$  &              &    0.893     \\
     & $5f^2 6d 7s$ & $ 5522_7$  &              &    1.054     \\[0.4pc]
Odd  & $5f 6d^2 7s$ & $ 4836_4$  &              &    0.765     \\
     & $5f 6d^2 7s$ & $ 5122_3$  &              &    0.625     \\
     & $5f 6d^2 7s$ & $ 6266_4$  &              &    0.919     \\
     & $5f 6d^2 7s$ & $ 6633_5$  &              &    0.975     \\
     & $5f 6d 7s^2$ & $ 7164_2$  &              &    0.827     \\
     & $5f 6d^2 7s$ & $ 7543_4$  &              &    0.806     \\
     & $5f 6d^2 7s$ & $ 9366_2$  &              &    0.991     \\
     & $5f 6d^2 7s$ & $ 9829_3$  &              &    0.783     \\
     & $5f 6d^2 7s$ & $^5\!I_6$  &              &    1.072
\end{tabular}
\end{ruledtabular}
\end{table}

Table~\ref{hfs} presents the hfs constants $A$ and $B$ calculated using the CI+MBPT and CI+all-order approaches, with RPA corrections included in both
calculations. For $^{231}$Pa$^+$, the nuclear spin is $I=3/2$, and the nuclear magnetic dipole and electric quadrupole
moments are $\mu/\mu_N = 2.01(2)$~\cite{Sto05} and $Q= -1.72(5) \, {\rm b}$~\cite{ChemLin}, respectively, where $\mu_N$ is the nuclear magneton
and b denotes the barn. We report the reduced quantities $A_t=A/g_I$ and $B_t=B/Q$, where $g_I=\mu/(\mu_N I)$ is the nuclear $g$-factor.

The combined QED and TEI corrections are listed in the column labeled $\Delta_1$, while $\Delta_2$ denotes the combined core Brueckner, structural radiation, two-particle, and normalization corrections. Both sets of corrections are important for accurately evaluating the hfs constants. Although $\Delta_2$ is
generally larger in magnitude, the relative contributions of the two corrections vary among the states.
\begin{table*}[t]
\caption{Reduced magnetic-dipole and electric-quadrupole hfs constants, $A_t$ (in MHz) and $B_t$ (in MHz/b), respectively, calculated using the CI+MBPT and
CI+all-order approaches. The combined QED and TEI corrections are listed in the column labeled
$\Delta_1$. The combined core Brueckner, structural radiation, two-particle, and normalization corrections are presented in the column
labeled $\Delta_2$. The final values are obtained by adding both corrections to the CI+all-order results.}
\label{hfs}%
\begin{ruledtabular}
\begin{tabular}{lcr|ccccr|ccccr}
  \multicolumn{3}{r|}{}           &              \multicolumn{5}{c|}{$A_t$}         &           \multicolumn{5}{c}{$B_t$} \\
     &  Config.     &    Level    & CI+MBPT & CI+All &$\Delta_1$&$\Delta_2$& Final  & CI+MBPT & CI+All &$\Delta_1$&$\Delta_2$& Final \\
\hline \\ [-0.8pc]
Even & $5f^2 7s^2$  &  $^3\!H_4$  &    440  &   401  &  -54     &    89    &   436  &    741  &  715   &   -15    &  -148    &  552  \\
     & $5f^2 6d 7s$ &  $ 848_5 $  &  -1088  & -1089  &  -14     &  -163    & -1266  &   1186  & 1183   &     9    &    73    & 1265  \\
     & $5f^2 6d 7s$ &  $ 1678_4$  &  -1266  & -1178  &   47     &  -295    & -1426  &    468  &  455   &    20    &   -74    &  401  \\
     & $5f^2 6d 7s$ &  $ 1765_6$  &   1921  &  1865  &    2     &   370    &  2237  &   1085  & 1057   &     5    &   -13    & 1049  \\
     & $5f^2 6d 7s$ &  $ 2351_5$  &   2075  &  2103  &   26     &   348    &  2477  &    383  &  322   &     4    &  -144    &  182  \\
     & $5f^2 7s^2$  &  $^3\!F_2$  &   -859  &  -235  &  401     &    29    &   195  &   -250  & -302   &   -17    &    63    & -256  \\
     & $5f^2 6d 7s$ &  $ 3824_3$  &  -1662  & -1679  &   -3     &  -298    & -1980  &    157  &  169   &    -1    &    73    &  241  \\
     & $5f^2 7s^2$  &  $^3\!H_5$  &    420  &   381  &  106     &    83    &   570  &    841  &  807   &   -62    &  -115    &  630  \\
     & $5f^2 6d 7s$ &  $ 4529_5$  &   1554  &  1458  & -114     &   191    &  1535  &    253  &  280   &    46    &    13    &  339  \\
     & $5f^2 6d 7s$ &  $ 4686_4$  &   2274  &  2282  &  122     &   422    &  2826  &    342  &  345   &    15    &    40    &  400  \\
     & $5f^2 6d 7s$ &  $ 4929_6$  &   -302  &  -527  &    4     &   -59    &  -582  &   1072  & 1117   &     0    &     7    & 1124  \\
     & $5f^2 6d 7s$ &  $ 5522_7$  &   1645  &  1586  &    7     &   314    &  1907  &   1300  & 1279   &     2    &   -17    & 1264  \\[0.4pc]
Odd  & $5f 6d^2 7s$ &  $ 4836_4$  &         &  -959  &  -64     &   122    &  -901  &         &  811   &   -11    &   -47    &  753  \\
     & $5f 6d^2 7s$ &  $ 5122_3$  &  -2079  & -2036  &  -17     &  -209    & -2262  &    331  &  326   &     1    &   -24    &  303  \\
     & $5f 6d^2 7s$ &  $ 6266_4$  &         &  1449  &    8     &   224    &  1681  &         &  310   &     5    &   -28    &  287  \\
     & $5f 6d^2 7s$ &  $ 6633_5$  &         &  1926  &   14     &   330    &  2270  &         &  672   &    -2    &   -46    &  624  \\
     & $5f 6d 7s^2$ &  $ 7164_2$  &         &   671  &  -43     &    25    &   653  &         &  -12   &    11    &   -39    &  -40  \\
     & $5f 6d^2 7s$ &  $ 7543_4$  &         &   314  &   45     &   -67    &   292  &         & 1022   &   -17    &   -76    &  929  \\
     & $5f 6d^2 7s$ &  $ 9366_2$  &         &  3035  &   43     &   380    &  3458  &         &   38   &    15    &     3    &   56  \\
     & $5f 6d^2 7s$ &  $ 9829_3$  &         &  -594  &   12     &   -69    &  -651  &         &  274   &   -31    &    -3    &  240  \\
     & $5f 6d^2 7s$ &  $^5\!I_6$  &         &  1689  &   12     &   298    &  1999  &         &  909   &     3    &   -61    &  851
\end{tabular}
\end{ruledtabular}
\end{table*}

The reduced magnetic-dipole constants $A_t$ are typically several hundred to several thousand MHz in magnitude. They are generally smaller for states
dominated by the $5f^2 7s^2$ configuration, in which the closed $7s$ shell makes no direct contribution
to the magnetic-dipole hyperfine interaction. By contrast, configurations with an open $7s$ shell can make substantial contributions.

The combined QED and TEI corrections, $\Delta_1$, are generally less than 15\% of the CI+all-order values. The main exceptions are the even-parity states
$^3\!H_5$ and $^3\!F_2$, both dominated by the $5f^2 7s^2$ configuration. For $^3\!H_5$, the correction to $A_t$ is approximately 28\% of the CI+all-order value. For $^3\!F_2$, the correction changes the sign of $A_t$. This behavior is associated with strong configuration mixing: the dominant
$5f^2 7s^2$ configuration has a weight of only 58\%, while the $5f^2 7s8s$ and $5f^2 6d7s$ configurations each have weights exceeding 10\%. The contributions from configurations containing unpaired $s$ electrons are sensitive to the corrections considered, resulting in a substantial change in $A_t(^3\!F_2)$.

The reduced electric-quadrupole constants $B_t$ are also typically several hundred to several thousand MHz/b in magnitude. All the odd-parity states considered, except $7164_2$, are dominated by the $5f6d^2 7s$ configuration. The $7164_2$ state is dominated by $5f6d7s^2$, in which the closed $7s$ shell does not contribute directly to the electric-quadrupole hfs interaction.
The small final value, $B_t(7164_2) \approx -40$ MHz/b, results from substantial cancellations among the single-electron contributions.

The $\Delta_2$ corrections are generally smaller than 30\% of the CI+all-order values, although there are exceptions, including
$B_t(2351_5)$ for even parity and $B_t(7164_2)$ for odd parity. The relative importance of these corrections therefore needs to be assessed on
a state-by-state basis.

For the even-parity states, we estimate the uncertainties in $A$ and $B$ to be approximately 30--35\%, based primarily on the differences
between the final results and the CI+MBPT values. This estimate does not apply to $A(5f^2 7s^2\,\,^3\!F_2)$, $A(5f^2 6d7s\,\,4929_6)$, and
$B(5f^2 6d7s\,\,2351_5)$, for which the differences are substantially larger. These estimates are intended as approximate indicators of the theoretical accuracy rather than accurately defined uncertainties.

For the odd-parity states, the comparison is more limited because only one low-lying state, $5f 6d^2 7s~ 5122_3$, is reproduced at the CI+MBPT level. The differences between the CI+all-order and CI+MBPT results can be large.
The final hfs constants for the odd-parity states should therefore be regarded as order-of-magnitude estimates rather than precision predictions.
\subsection{Electric-dipole transition amplitudes}
We calculate the reduced electric-dipole matrix elements $\langle 5f^2 7s^2\,^3\!H_4 \|D\|{\rm odd}\rangle$, where the electric-dipole operator
is defined as ${\bf D} = -e\sum_i{\bf r}_i$, with $e$ denoting the elementary charge and ${\bf r}_i$ the position vector of the $i$th electron. The sum extends over all electrons. The calculations are performed for all electric-dipole-allowed transitions from odd-parity states to the ground state, $5f^2 7s^2\,^3\!H_4$. The results are presented in Table~\ref{E1} in units of $ea_B$, where $a_B$ is the Bohr radius.

The matrix elements were evaluated using the CI+all-order approach with the $22spdf\!g$ CI
space, including RPA corrections. As for the hfs constants, we calculated the $\Delta_1$ and $\Delta_2$ corrections to the
$E1$ transition amplitudes. The $\Delta_1$ corrections are generally less than 10\% of the CI+all-order values, with one exception:
the transition between the $5f 6d^2 7s~ 6266_4$ state and the $5f^2 7s^2~^3\!H_4$ ground state.
For this transition, the CI+all-order matrix element is particularly small, and the $\Delta_1$ correction is comparable to the uncorrected value.
The final matrix element is 0.006~$ea_B$. The $\Delta_2$ corrections are generally smaller than 25\% of the CI+all-order values.
\begin{table}[tbp]
\caption{Reduced electric-dipole matrix elements (in $ea_B$) of the transitions between odd-parity states and the ground state $5f^2 7s^2~^3\!H_4$,
calculated using the CI+all-order approach. The combined QED and TEI corrections are listed in the column labeled
$\Delta_1$ and the combined core Brueckner, structural radiation, two-particle, and normalization corrections are listed in the column
labeled $\Delta_2$. The final values are obtained by adding both corrections to the CI+all-order results.}
\label{E1}%
\begin{ruledtabular}
\begin{tabular}{llcccc}
 Config.     &   Level     &   CI+All  & $\Delta_1$ & $\Delta_2$ &  Final  \\
\hline \\ [-0.5pc]
$5f 6d^2 7s$ & $ 4836_4 $  &    0.137  &    0.006   &   0.004    &   0.147 \\
$5f 6d^2 7s$ & $ 5122_3 $  &    0.254  &    0.013   &  -0.014    &   0.253 \\
$5f 6d^2 7s$ & $ 6266_4 $  &    0.010  &   -0.005   &   0.001    &   0.006 \\
$5f 6d^2 7s$ & $ 6633_5 $  &    0.184  &    0.013   &  -0.018    &   0.179 \\
$5f 6d^2 7s$ & $ 7543_4 $  &    0.154  &   -0.002   &  -0.036    &   0.116 \\
$5f 6d^2 7s$ & $ 9829_3 $  &    0.039  &   -0.002   &   0.005    &   0.042
\end{tabular}
\end{ruledtabular}
\end{table}
\section{Conclusions and prospects}
We have carried out CI+all-order calculations of the energy levels, $g$-factors, hyperfine-structure constants, and electric-dipole transition amplitudes of singly ionized protactinium. Pa$^+$ was treated as a four-valence-electron system, with core-valence correlations included to all orders within the linearized coupled-cluster single-double method.

The calculated excitation energies exhibit good convergence with respect to the CI space: the differences between the $20spdf\!g$ and $22spdf\!g$ calculations do not exceed $40~\mathrm{cm}^{-1}$ for the states considered. Comparison with experiment demonstrates that TEI corrections are important for many states, shifting their energies by several hundred cm$^{-1}$. With these corrections included, the calculated excitation energies show reasonable agreement with the available experimental data for both even- and odd-parity states.

We have also calculated $g$-factors and hfs constants for the states listed in Tables~\ref{g} and~\ref{hfs}. The calculated $g$-factors agree well with the few available experimental values. The hyperfine constants and electric-dipole matrix elements provide theoretical predictions for states whose properties have not yet been measured and may be useful in future experimental studies of the Pa$^+$ spectrum. The odd-parity hfs constants are less well constrained than the even-parity results because the comparison with CI+MBPT calculations is limited for the odd-parity states.
\begin{acknowledgments}

We are grateful to A.~Kramida for helping us obtain access to the experimental data.
This work has been supported by NSF Award 2309254, 2608300, and US Office of Naval Research Grant N000142512105.
The calculations were performed using Information Technologies resources at the University of Delaware, specifically the Caviness and DARWIN high-performance computing clusters.
\end{acknowledgments}


%

\end{document}